\documentclass[12pt]{article}

\usepackage[T1]{fontenc}
\usepackage[utf8]{inputenc}
\usepackage{lmodern}
\usepackage[a4paper,margin=2.4cm]{geometry}
\usepackage{amsmath,amssymb,bm}
\usepackage{graphicx}
\usepackage{xcolor}
\usepackage{booktabs}
\usepackage{needspace}
\usepackage{authblk}
\usepackage{microtype}
\usepackage{hyperref}
\usepackage{caption}

\graphicspath{{figures/}}
\hypersetup{hidelinks}
\newcommand{\E}{\mathcal E}
\newcommand{\Lz}{\mathcal L}

\newcommand{\Ah}{\widehat A_\phi}

\newcommand{\dd}{\mathrm d}
\newcommand{\msin}{r_{\rm ms}^{\rm in}}
\newcommand{\msout}{r_{\rm ms}^{\rm out}}
\newcommand{\doi}[1]{\href{https://doi.org/#1}{doi:#1}}

\title{Charged-Particle Circular Orbits around a Schwarzschild Black Hole with a Finite-Width Equatorial Current Source}
\author[1]{Fatimah H. Alhazmi\thanks{Email: g202318130@kfupm.edu.sa}}
\author[1]{A. M. Al Zahrani\thanks{Corresponding author. Email: amz@kfupm.edu.sa}}
\affil[1]{Physics Department, King Fahd University of Petroleum and Minerals, Dhahran 31261, Saudi Arabia}
\date{}

\begin{document}
\maketitle

\begin{abstract}
We study circular orbits of charged particles around a Schwarzschild black hole threaded by the magnetic field of a smooth finite-width equatorial current distribution. We construct an axis-regular source, retain both algebraic circular-orbit branches, and fix the coupling sign through the distant-loop limit, in which strong positive coupling drives the inner marginally stable orbit toward the horizon. We map orbit existence, radial stability, vertical stability, and bound-orbit status for both coupling signs. For positive coupling, radially stable equatorial orbits may separate into an inner band and a detached outer band, with a radial-instability gap between them. For negative coupling, the corresponding separation is produced mainly by loss of an admissible positive-angular-momentum orbit. We also identify stable off-equatorial circular-orbit families. Convergence tests and direct integration verify the principal boundaries. A regular current source can therefore reorganize the circular-orbit structure rather than merely shift the Schwarzschild innermost stable orbit.
\end{abstract}

\noindent\textbf{Keywords:} black holes; charged-particle dynamics; magnetized black holes; current-generated magnetic fields; circular-orbit stability; halo orbits

\vspace{0.7em}
\section{Introduction}\label{sec:intro}

Among the brightest steady objects in the universe are black holes with active accretion disks. Circular motion provides the basic kinematic structure of a disk, particularly when the orbiting plasma is collisionless or weakly collisional, a regime that is not astrophysically uncommon~\cite{Zajacek2018}. The study of circular orbits around black holes is therefore important for understanding accretion. A circular orbit of special interest is the innermost stable circular orbit (ISCO), which marks the inner edge of a geometrically thin, radiatively efficient disk in the standard low-luminosity picture~\cite{FrolovZelnikov,Abramowicz2010}.

The environment near an astrophysical black hole is more complicated than the vacuum geometry. In addition to hydrodynamic and radiative effects, electromagnetic fields can strongly modify charged-particle motion. There is abundant observational evidence that astrophysical black holes are magnetized~\cite{Daly2019,Piotrovich2015a,Piotrovich2015b,Silantev2013,Piotrovich2010,EHT2021}. These fields are sustained by currents in the surrounding plasma~\cite{RomeroVila,Punsly}. Estimates commonly reach approximately $10^8\,\mathrm{G}$ near stellar-mass black holes and $10^4\,\mathrm{G}$ around supermassive black holes~\cite{Daly2019,Piotrovich2015a,Piotrovich2015b,Silantev2013}. Charged-particle circular orbits in magnetized black-hole spacetimes have consequently been studied in many settings; see Refs.~\cite{AlZahrani2021,AlZahrani2022} and the references therein.

A substantial part of this literature uses the asymptotically uniform test field introduced by Wald~\cite{Wald1974}.
Such a field is an excellent local model in a region well inside a distant current loop, and its Lorentz force can bring a charged-particle ISCO close to the horizon. A current generated by an accretion structure, however, produces a field that is approximately uniform only inside the source and dipole-like far outside it. The exact electromagnetic field of a thin current loop around a black hole was introduced in Refs.~\cite{Petterson1974,Petterson1975} and generalized in Ref.~\cite{BicakDvorak1977}. Related orbit and accretion problems were considered in Refs.~\cite{Chitre1975,Iyer1985,Preti2004,Khan2024}. A recent analysis of charged particles in a Schwarzschild spacetime with an external dipole magnetosphere of black-hole mimickers gave a detailed classification of equatorial and off-equatorial circular orbits and emphasized the role of vertical stability in the appearance of off-equatorial families~\cite{StuchlikVrbaTursunov2026}.

The ideal thin loop is useful as a reference, but it is singular at the source. Its field is smooth away from the ring, uniform-field-like in the interior, and dipole-like in the exterior. Close to the ring, however, the singular field produces divergent behavior and an unphysical effective potential~\cite{KolosKofron2026}. This is precisely the region in which different circular-orbit branches can meet or terminate. We therefore take a smooth finite-width equatorial current distribution as the main source and retain the thin loop only as a limiting check away from the source.

The closest earlier studies have complementary aims. Reference~\cite{Khan2024} considered equatorial circular motion and radial ISCOs in the piecewise interior and exterior field of an ideal current loop, including particles with electric charge and an intrinsic magnetic dipole moment. It did not regularize the loop or test vertical stability in the source region. Reference~\cite{KolosKofron2026} analyzed charged-particle dynamics in the exact zero-width loop field, classified attractive and repulsive Lorentz-force configurations, and emphasized that the divergent effective potential at the loop calls for a finite-width source. The present work implements that regularization directly in Maxwell's equations, follows both roots of the charged-particle circular-orbit condition, and separates orbit existence, radial stability, vertical stability, and bound-orbit status. These distinctions are essential near the source, where two admissible roots may coexist at the same radius and have different properties.

The magnetic field is treated as a test field. The relevant small parameter is the dimensionless field amplitude $B_{\max}M$: the curvature produced by the electromagnetic stress-energy is smaller than the black-hole curvature by order $(B_{\max}M)^2$. In Gaussian geometrized units,
\begin{equation}\label{eq:test-field-scale}
 BM=4.24\times10^{-20}
 \left(\frac{B}{1\,\mathrm{G}}\right)
 \left(\frac{M}{M_\odot}\right).
\end{equation}
Thus, $B=10^8\,\mathrm{G}$ around a $10M_\odot$ black hole gives $BM\simeq4.2\times10^{-11}$, while $B=10^4\,\mathrm{G}$ around a $10^8M_\odot$ black hole gives $BM\simeq4.2\times10^{-8}$. The corresponding backreaction measures are below $2\times10^{-21}$ and $2\times10^{-15}$, respectively. The Lorentz coupling $qBM/m$, however, can still be large because the charge-to-mass ratio may be large. A large value of $|b|=|qI/m|$ therefore does not by itself imply appreciable backreaction; a physical realization must separately satisfy $B_{\max}M\ll1$.

The prescribed current should be viewed as an idealized, quasi-stationary azimuthal current-carrying annulus in an accretion flow or magnetosphere. Such an annulus produces a poloidal field that is approximately uniform on scales well inside the current-carrying region and dipole-like farther out. The present model does not attempt to solve the magnetohydrodynamic or force-free equilibrium that creates and maintains the current. We neglect plasma self-consistency, pressure and collisional forces, charge separation, radiation reaction, time dependence of the source, and the gravitational backreaction of the current and electromagnetic field. The stationary treatment is most appropriate when the current distribution evolves on a timescale long compared with the orbital period of the test particle.

We examine how the equatorial marginal-stability radii depend on the signed magnetic coupling and the current-source radius. We also determine the part of each radial band that survives vertical perturbations, impose the bound-orbit condition separately, and study off-equatorial circular orbits supported by the same field.

A sign convention is physically useful only if the orientation of the current is fixed. We fix it by requiring that, when the source radius is much larger than the black-hole radius, the interior field approaches a positive Wald-type flux function. In this limit, the inner marginally stable radius approaches the horizon for large positive coupling. This check removes the otherwise trivial simultaneous sign freedom of the vector potential and the coupling parameter. With this positive-current orientation, $b>0$ means $qI>0$ and $b<0$ means $qI<0$. Both signs are included, so no particular charged species is assumed to dominate the dynamics.

The paper is organized as follows. Section~\ref{sec:field} constructs the finite-width current-generated field and introduces the integrals of motion. Section~\ref{sec:eq} establishes the equatorial circular-orbit and stability conditions and presents the signed stability maps. Section~\ref{sec:halo} discusses off-equatorial circular orbits. Section~\ref{sec:conclusion} summarizes the results. Numerical details and convergence tests are given in the appendices.

Throughout this work, we use geometrized Gaussian units $G=c=k=1$, where $k$ is the Coulomb electrostatic constant, and the metric signature $(-,+,+,+)$. The Maxwell and field-tensor signs are stated explicitly below.

\section{Magnetic field and integrals of motion}\label{sec:field}

The Schwarzschild line element is
\begin{align}\label{eq:metric}
 \dd s^2={}&-f\,\dd t^2+f^{-1}\dd r^2+r^2\dd\theta^2
 +r^2\sin^2\theta\,\dd\phi^2,\\
 f={}&1-\frac{2M}{r}.
\end{align}
Stationarity and axisymmetry allow a magnetostatic gauge in which
\begin{equation}\label{eq:ansatz}
 A_\mu\dd x^\mu=A_\phi(r,\theta;I)\dd\phi,
 \qquad A_\phi(r,\theta;I)=I\Ah(r,\theta),
\end{equation}
where $I$ is the signed total azimuthal current and $\Ah$ is the potential per unit current. The source is neutral and purely azimuthal,
\begin{equation}
 J^\mu=J^\phi(r,\theta)\delta^\mu_\phi.
\end{equation}

We use the convention
\begin{equation}\label{eq:maxwell-convention}
 \nabla_\nu F^{\mu\nu}=4\pi J^\mu,
 \qquad F_{\mu\nu}=\partial_\mu A_\nu-\partial_\nu A_\mu.
\end{equation}
With Eq.~\eqref{eq:ansatz}, the $\mu=\phi$ equation becomes
\begin{equation}\label{eq:maxwell-aphi}
 \partial_r\!\left(f\partial_r A_\phi\right)
 +\frac{1}{r^2}\left(\partial_\theta^2 A_\phi-\cot\theta\,\partial_\theta A_\phi\right)
 =-4\pi r^2\sin^2\theta\,J^\phi.
\end{equation}
The minus sign in Eq.~\eqref{eq:maxwell-aphi} follows from the ordering of the indices in Eq.~\eqref{eq:maxwell-convention}; it is also the sign used in the numerical calculation.

The current is normalized by its flux through a meridional surface,
\begin{equation}\label{eq:Itot}
 I_{\rm tot}=\int_{2M}^{\infty}\!\int_0^\pi J^\phi r^2\sin\theta\,\dd\theta\dd r.
\end{equation}
We choose
\begin{equation}\label{eq:current-density}
 J^\phi=\frac{I}{r^2\sin\theta}\rho(r,\theta),
 \qquad
 \int_{2M}^{\infty}\!\int_0^\pi\rho(r,\theta)\,\dd\theta\dd r=1,
\end{equation}
so that $I_{\rm tot}=I$. This fixes the normalization used throughout: the particle--field coupling is $b=qI/m$, displayed explicitly again in Eq.~\eqref{eq:b}. The unit-current potential obeys
\begin{multline}\label{eq:unit-field}
 \partial_r\!\left(f\partial_r\Ah\right)
 +\frac{1}{r^2}\left(\partial_\theta^2\Ah
 -\cot\theta\,\partial_\theta\Ah\right)\\
 =-4\pi\sin\theta\,\rho(r,\theta).
\end{multline}

Let $\mu=\cos\theta$. To make the physical azimuthal current vanish smoothly on the axis, the default source is chosen as
\begin{equation}\label{eq:rho-gaussian}
 \rho_G=N_G
 \exp\!\left[-\frac{(r-r_0)^2}{2\sigma_r^2}\right]
 \sin\theta\,
 \exp\!\left[-\frac{\mu^2}{2\sigma_\mu^2}\right],
\end{equation}
where $N_G$ is fixed by Eq.~\eqref{eq:current-density}. The width $\sigma_\mu$ is the rms width in $\mu$ to exponentially small truncation corrections. The factor $\sin\theta$ is not part of the meridional normalization measure. It enforces exact regularity on the symmetry axis: the orthonormal current component is $J^{\hat\phi}=r\sin\theta J^\phi=(I/r)\rho$, and therefore vanishes at $\theta=0,\pi$. The Gaussian factor by itself would be only exponentially small, rather than identically zero, on the axis. As a source-shape check, we use the compact smooth profile
\begin{equation}\label{eq:rho-bump}
 \rho_H=N_H B\!\left(\frac{r-r_0}{\Delta_r}\right)
 \sin\theta\,B\!\left(\frac{\mu}{\Delta_\mu}\right),
\end{equation}
with
\begin{equation}\label{eq:bump}
 B(x)=
 \begin{cases}
  \exp[-1/(1-x^2)],& |x|<1,\\
  0,&|x|\geq1.
 \end{cases}
\end{equation}
The bump widths are matched to the Gaussian rms widths by $\Delta_r=\sigma_r/\eta$ and $\Delta_\mu=\sigma_\mu/\eta$, where
\begin{equation}
 \eta^2=\frac{\int_{-1}^{1}x^2B(x)\dd x}{\int_{-1}^{1}B(x)\dd x}
 \simeq0.1581,
 \qquad \eta\simeq0.3976.
\end{equation}

Both profiles are reflection symmetric. Unless stated otherwise, we use
\begin{equation}\label{eq:default-source}
 r_0=8M,\qquad \sigma_r=0.20M,\qquad \sigma_\mu=0.10.
\end{equation}

\begin{table}[htbp]
 \caption{Default Gaussian source parameters. The radial quantities are given in units of $M$.}
 \label{tab:default-source}
 \centering
 \begin{tabular}{lll}
 \toprule
 Parameter & Meaning & Value \\
 \midrule
 $r_0/M$ & source-center radius & $8$ \\
 $\sigma_r/M$ & radial rms width & $0.20$ \\
 $\sigma_\mu$ & rms width in $\mu=\cos\theta$ & $0.10$ \\
 $I_{\rm tot}/I$ & total-current normalization & $1$ \\
 \bottomrule
 \end{tabular}
\end{table}

These values define an illustrative narrow source, with $\sigma_r/r_0=0.025$; they are not intended as a unique model of an accretion flow. They remove the thin-loop singularity while keeping the current concentrated near $r=r_0$ and well resolved numerically. Repeating the calculation for $0.10M\leq\sigma_r\leq0.40M$ and $0.05\leq\sigma_\mu\leq0.20$, as well as for the matched compact bump, preserves the qualitative signed stability structure. To test a substantially broader current distribution, we also repeated the calculation for $\sigma_r=1.60M$ and $\sigma_\mu=0.20$, so that $\sigma_r/r_0=0.20$. The separated locally stable sectors for both signs of $b$ and a stable off-equatorial family persist. \ref{app:convergence} gives the corresponding quantitative intervals. The positions of source-local boundaries shift, as expected, but the main stability topology is not tied to a narrowly confined ring.

The potential is expanded as
\begin{equation}\label{eq:multipoles}
 \Ah(r,\theta)=\sum_{\ell=1}^{\infty}a_\ell(r)\Theta_\ell(\theta),
 \qquad \Theta_\ell(\theta)=\sin\theta P_\ell^1(\cos\theta),
\end{equation}
and the radial functions satisfy
\begin{equation}\label{eq:radial-mode}
 \frac{\dd}{\dd r}\left(f\frac{\dd a_\ell}{\dd r}\right)
 -\frac{\ell(\ell+1)}{r^2}a_\ell=S_\ell(r).
\end{equation}
Only odd multipoles contribute. Indeed, equatorial reflection gives $\Theta_\ell(\pi-\theta)=(-1)^{\ell+1}\Theta_\ell(\theta)$, so the symmetric source projects only onto odd $\ell$. The homogeneous modes are chosen to be regular at the horizon and decaying at infinity. \ref{app:field} gives the Green-function construction.

\begin{figure}[htbp]
 \includegraphics[width=\columnwidth]{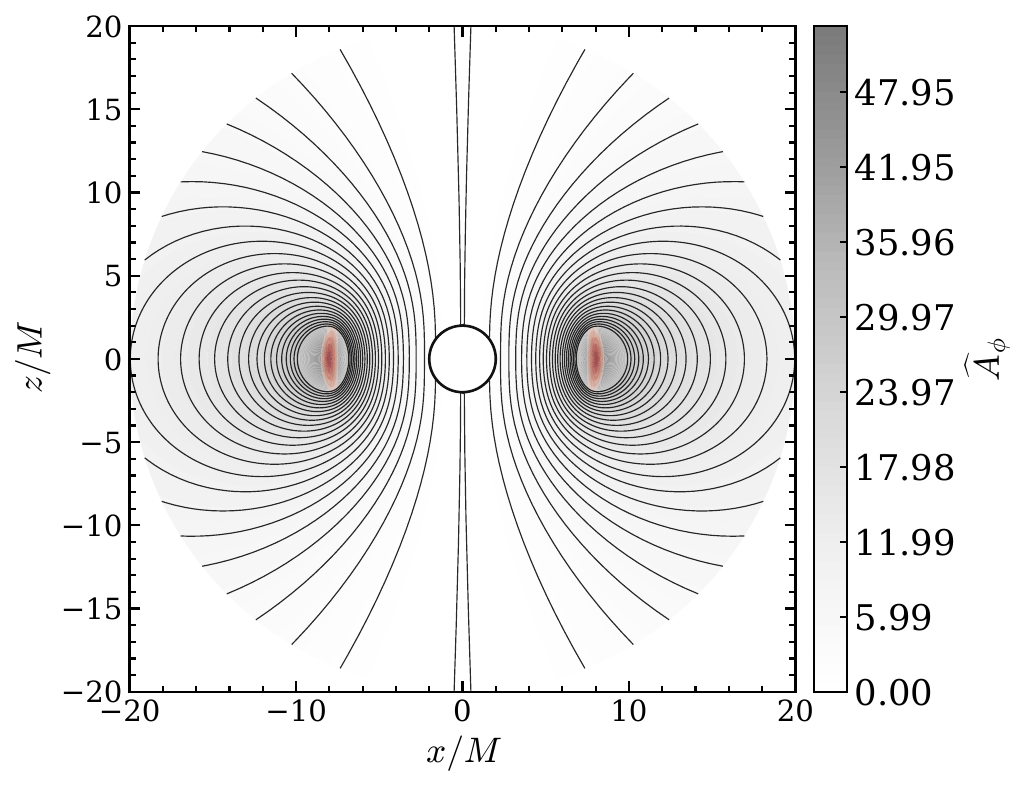}
 \caption{Unit-current potential $\Ah$ for the default Gaussian torus. Black curves are contours of $\Ah$, the shaded red region marks the source cross section, and the white circle is the horizon. The angular width is measured in $\mu=\cos\theta$.}
 \label{fig:field}
\end{figure}

We fix the positive current orientation by requiring $\Ah>0$ on the equator in the interior of the source. For a distant source,
\begin{equation}\label{eq:distant-loop}
 \Ah=C(r_0)r^2\sin^2\theta+\text{higher multipoles},
 \qquad C(r_0)>0.
\end{equation}
The leading term is the Schwarzschild uniform-field solution~\cite{Wald1974,FrolovShoom}. For an infinitesimally thin circular loop in the weak-field distant-source limit, $B_{\rm in}=2\pi I/r_0$ and $A_\phi=(B_{\rm in}/2)r^2\sin^2\theta$. Thus, at fixed total current,
\begin{equation}\label{eq:C-scaling}
 C(r_0)=\frac{\pi}{r_0}\left[1+O\!\left(\frac{M}{r_0},\frac{\sigma_r^2}{r_0^2},\sigma_\mu^2\right)\right].
\end{equation}
The coefficient $\pi/r_0$ is the flat-space thin-loop value; curvature and finite source width provide the indicated corrections. Defining
\begin{equation}\label{eq:beta}
 \beta=bC(r_0),
\end{equation}
the horizon-approaching inner marginally stable branch occurs for $\beta>0$. Because $C(r_0)>0$, this identifies it with positive $b$. \ref{app:large-loop} verifies the limit numerically and analytically.

\subsection{Constants of motion}

From now on, $A_\phi$ denotes the unit-current potential $\Ah$; the physical potential is $IA_\phi$. For a particle of mass $m$, charge $q$, and four-velocity $u^\mu$, stationarity and axisymmetry give
\begin{align}
 \E&=-\frac{P_t}{m}=f\dot t,\label{eq:E}\\
 \Lz&=\frac{P_\phi}{m}=r^2\sin^2\theta\,\dot\phi+bA_\phi(r,\theta),\label{eq:L}
\end{align}
where
\begin{equation}\label{eq:b}
 b=\frac{qI}{m},\qquad P_\mu=mu_\mu+qA_\mu.
\end{equation}
With the normalization of Eq.~\eqref{eq:current-density}, $I$ and $b$ are dimensionless in the adopted units. It is useful to define the mechanical angular momentum
\begin{equation}\label{eq:Pi}
 \Pi(r,\theta)=\Lz-bA_\phi(r,\theta).
\end{equation}
The four-velocity normalization becomes
\begin{equation}\label{eq:energy-eq}
 \dot{r}^{\,2}+r^2f\dot{\theta}^{\,2}=\E^2-V(r,\theta),
\end{equation}
with
\begin{equation}\label{eq:V}
 V(r,\theta)=f\left[1+\frac{\Pi^2(r,\theta)}{r^2\sin^2\theta}\right].
\end{equation}
The dynamics is invariant under reflection about the equatorial plane. It is also invariant under
\begin{equation}\label{eq:symmetry}
 \phi\rightarrow-\phi,\qquad \dot\phi\rightarrow-\dot\phi,
 \qquad \Lz\rightarrow-\Lz,\qquad b\rightarrow-b.
\end{equation}
We therefore keep the sector $\Lz>0$ and allow $b$ to take both signs without loss of generality.

\section{Equatorial circular orbits}\label{sec:eq}

On the equatorial plane, $\theta=\pi/2$ and $\dot\theta=0$, and
\begin{align}\label{eq:V0}
 \dot r^2&=\E^2-V_0(r),\\
 V_0&=f\left(1+\frac{\Pi^2}{r^2}\right),
 \qquad \Pi=\Lz-bA_\phi(r,\pi/2).
\end{align}
A circular orbit satisfies
\begin{equation}\label{eq:circular}
 \E^2=V_0,
 \qquad \frac{\partial V_0}{\partial r}\bigg|_{\Lz}=0.
\end{equation}
The radial equation is quadratic in $\Pi$,
\begin{equation}\label{eq:quadratic}
 \left(f'-\frac{2f}{r}\right)\Pi^2
 -2fbA_{\phi,r}\Pi+f'r^2=0.
\end{equation}

Writing the coefficients as $Q_2$, $Q_1$, and $Q_0$, the two algebraic roots are
\begin{equation}\label{eq:roots}
 \Pi_\pm=\frac{-Q_1\pm\sqrt{D}}{2Q_2},
 \qquad D=Q_1^2-4Q_2Q_0,
\end{equation}
with the linear limit used at $r=3M$, where $Q_2=0$. For every root, we reconstruct
\begin{equation}
 \Lz=\Pi+bA_\phi,
 \qquad \E=\sqrt{V_0},
\end{equation}
and impose
\begin{equation}\label{eq:admissibility}
 D\geq0,\qquad \Lz>0,\qquad V_0>0.
\end{equation}
Both roots are retained. On the equatorial plane the physical azimuthal direction is determined by the mechanical angular momentum,
\begin{equation}\label{eq:phidot-direction}
 \dot\phi=\frac{\Pi}{r^2},
\end{equation}
so the two algebraic roots can describe motion in opposite azimuthal directions even when both have $\Lz>0$. The bound-orbit condition is imposed separately as
\begin{equation}\label{eq:bound}
 \E<1.
\end{equation}
This distinction matters because a locally stable orbit need not be bound, and two admissible roots at the same $(b,r)$ can have different energies, directions of motion, and stability properties.

Radial stability at fixed $\Lz$ requires
\begin{equation}\label{eq:radial-stable}
 V_{0,rr}>0,
\end{equation}
and a radial marginal-stability boundary satisfies $V_{0,rr}=0$. Reflection symmetry makes the mixed Hessian derivative vanish on the equator. The vertical condition is therefore
\begin{equation}\label{eq:vertical-stable}
 K_\theta\equiv V_{,\theta\theta}\big|_{\theta=\pi/2}>0.
\end{equation}

The explicit equatorial curvature is
\begin{equation}\label{eq:Ktheta}
 K_\theta=\frac{2f}{r^2}
 \left(\Pi^2-b\Pi A_{\phi,\theta\theta}\right)_{\theta=\pi/2}.
\end{equation}

The positive $\Pi^2$ term is the kinematic restoring contribution associated with a displacement away from the equator at fixed canonical angular momentum. The term containing $A_{\phi,\theta\theta}$ measures the angular curvature of the magnetic flux function. Depending on the sign of $b\Pi A_{\phi,\theta\theta}$, the magnetic field can strengthen the restoring force or overcome it and make an otherwise radially stable orbit vertically unstable.

An equatorial circular orbit is locally stable only when Eqs.~\eqref{eq:radial-stable} and \eqref{eq:vertical-stable} both hold.

\subsection{Stability regions}

\begin{figure}[htbp]
 \centering
 \includegraphics[width=0.485\textwidth]{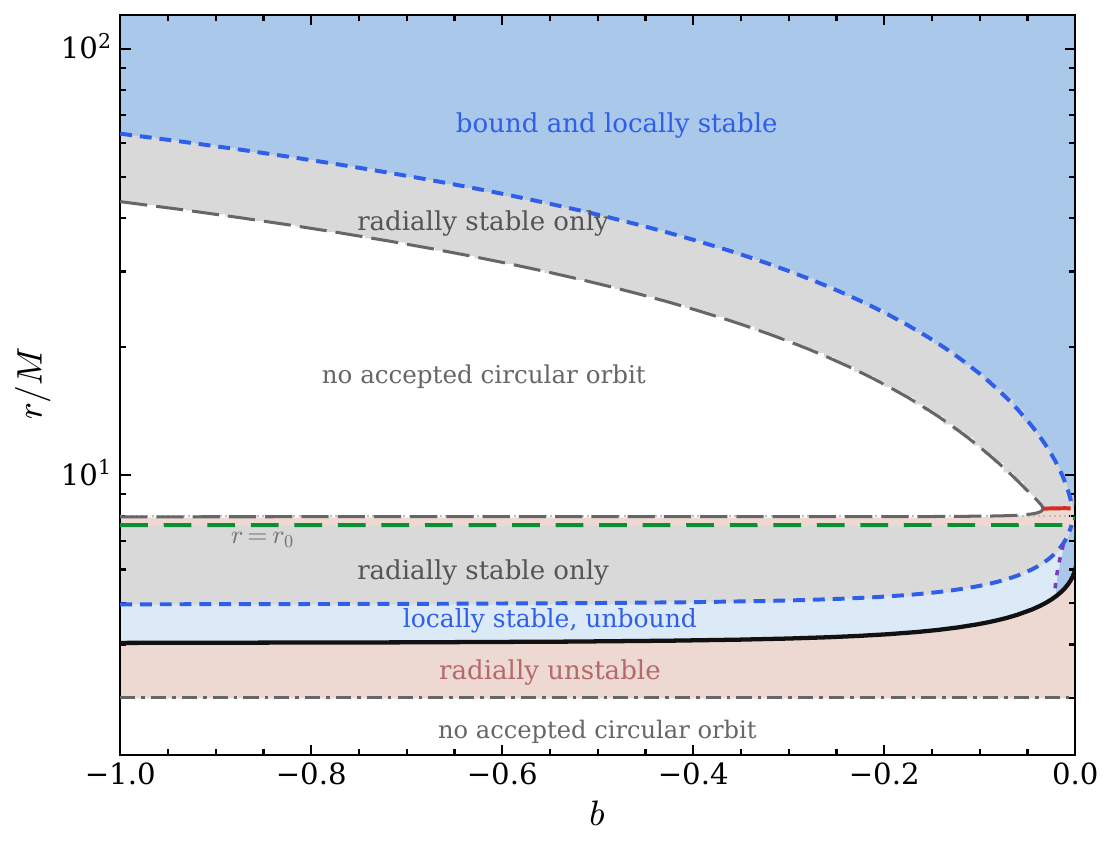}\hfill
 \includegraphics[width=0.485\textwidth]{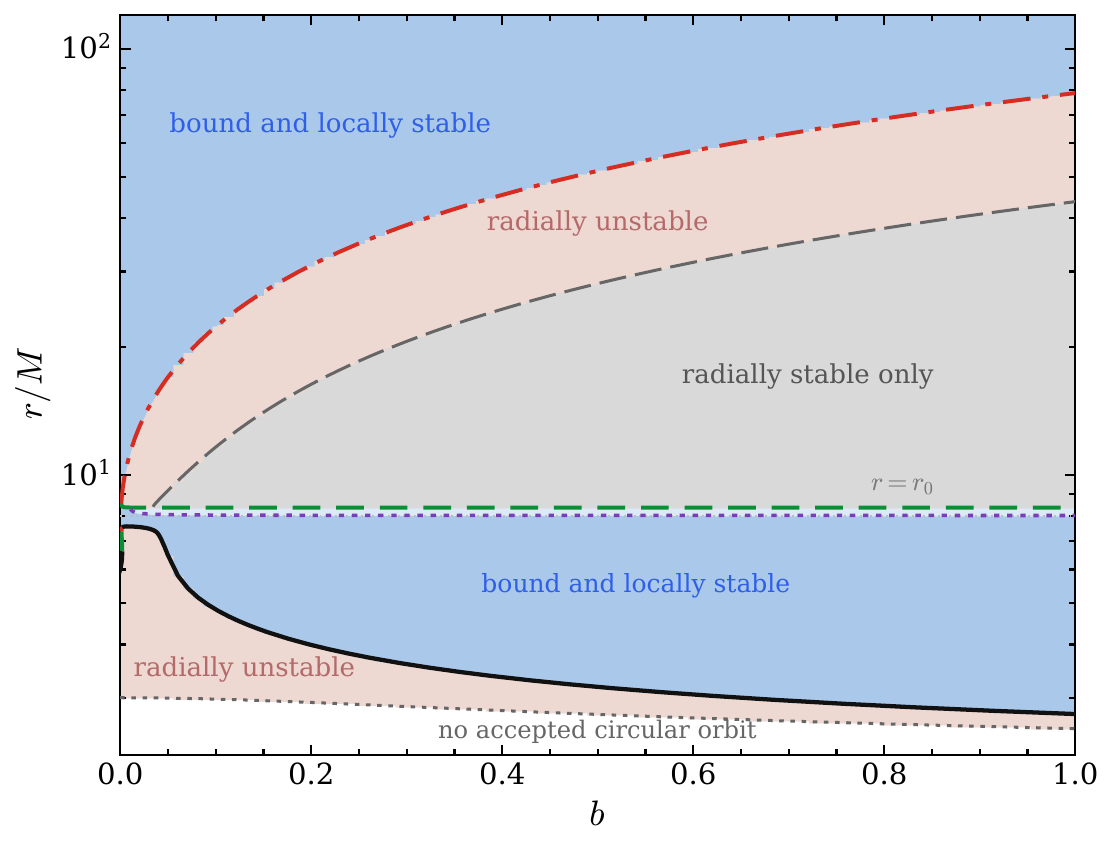}
 \caption{Equatorial circular-orbit stability for the default source. Left: negative magnetic coupling. Right: positive magnetic coupling. White: no accepted circular orbit in the chosen $\Lz>0$ sector (real roots with $\Lz\leq0$ may still exist); light red: radially unstable; gray: radially stable but vertically unstable; pale blue: locally stable but unbound; dark blue: bound and locally stable. Both algebraic circular-orbit roots are tested, and the color records the strongest class present at each $(b,r)$. A locally stable orbit need not be bound. The horizontal dotted line marks the source radius $r=r_0$.}
 \label{fig:signed-map}
\end{figure}

Figure~\ref{fig:signed-map} summarizes the equatorial circular-orbit stability for the default Gaussian source. The left panel shows negative $b$, and the right panel shows positive $b$. The colors have a direct meaning. White means that no accepted circular orbit exists in the chosen $\Lz>0$ sector; real circular roots with $\Lz\leq0$ may still exist there and are related to the opposite sector by Eq.~\eqref{eq:symmetry}. Light red means that accepted circular orbits exist but are radially unstable. Gray means that at least one accepted orbit is radially stable but none is vertically stable. Pale blue means that at least one orbit is stable against both radial and vertical perturbations but is unbound, $\E\geq1$. Dark blue means that at least one orbit is bound, $\E<1$, and stable in both directions. Thus Fig.~\ref{fig:signed-map} combines the two algebraic roots by taking the union of the stated properties at each $(b,r)$; it is not a plot of a single continuously selected root. The two blue shades together identify local stability; their difference records whether the conservative test-particle orbit is bound. For disk applications, radial and vertical stability are the primary kinematic requirements, while $\E<1$ is an additional energetic classification.

For positive $b$, the inner and distant stable regions can be separated by a radially unstable region. For negative $b$, they can be separated mainly by a region in which no accepted $\Lz>0$ orbit exists. For the default source, three locally stable radial bands occur only in the narrow interval
\begin{equation}\label{eq:three-band-range}
 1.38122\times10^{-3}<b<2.11688\times10^{-3}.
\end{equation}
For example, at $b=1.75\times10^{-3}$ the three locally stable intervals are approximately $[6.32159,7.04655]M$, $[7.49622,8.45245]M$, and $[8.92781M,\infty)$. Outside this small-coupling window the additional source-local splitting disappears.

A concrete example also illustrates how the two algebraic branches are combined in Fig.~\ref{fig:signed-map}. At $b=+0.10$ and $r=8.30M$, one accepted root has $\Pi=-0.7192$, $\Lz=4.3090M$, and $\E=0.87449$; it moves toward decreasing $\phi$, is radially stable, and is vertically unstable. The second has $\Pi=18.0736$, $\Lz=23.1018M$, and $\E=2.08762$; it moves toward increasing $\phi$ and is locally stable but unbound. The map therefore records the strongest stability class present at that point rather than assigning a unique orbit to each pixel.

The two separations have different origins. Across a finite-width source, the radial derivatives of $A_\phi$ change rapidly and deform the two roots of the circular-orbit equation. For positive $b$, a root can remain admissible while $V_{0,rr}$ becomes negative, producing a genuine radial-instability interval. For negative $b$, the corresponding root can instead terminate or leave the chosen $\Lz>0$ sector, producing an existence gap. The agreement of the Gaussian and compact-bump models away from the source shows that the detached outer structure is not an artifact of one smoothing function, although the precise source-local boundaries depend on the width and profile.

\subsection{Dependence on the source}

\begin{figure}[htbp]
 \centering
 \includegraphics[width=0.48\textwidth]{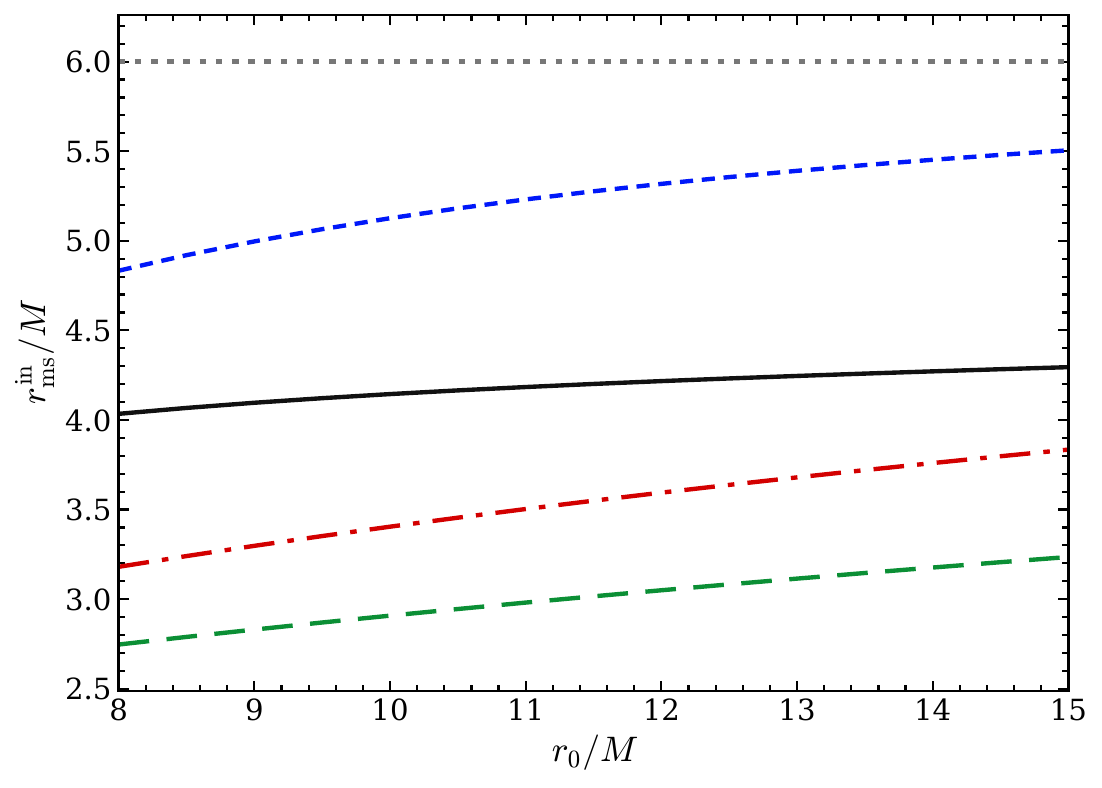}\hfill
 \includegraphics[width=0.48\textwidth]{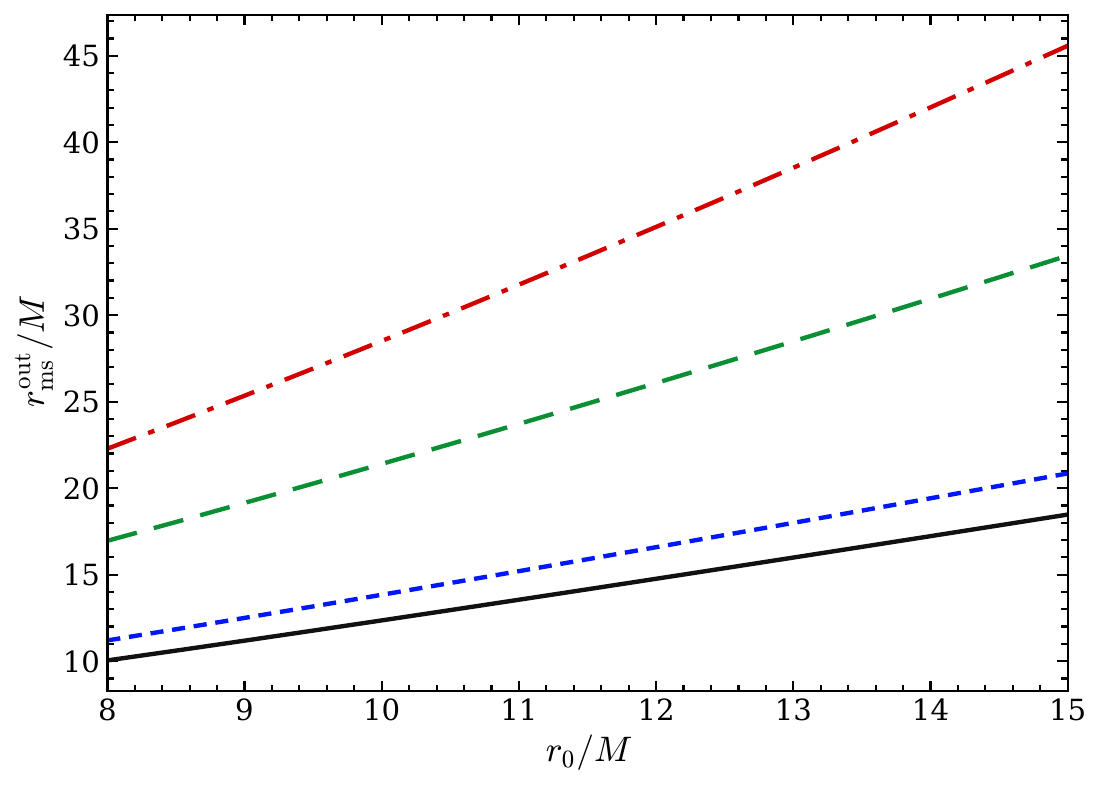}
 \caption{Dependence on the Gaussian source center at fixed total current and fixed absolute source widths. The horizontal axis is $r_0/M$. Left: the inner radial marginal-stability radius $\msin/M$ for $b=-1$ (solid black), $0$ (gray dotted), $+0.1$ (blue short-dashed), $+0.5$ (red dash-dotted), and $+1$ (green dashed); the horizontal dotted line is the Schwarzschild value $6M$. Right: the detached outer radial marginal-stability radius $\msout/M$ for $b=+0.005$ (solid black), $+0.010$ (blue short-dashed), $+0.050$ (green dashed), and $+0.100$ (red dash-dotted). The outer boundary is more sensitive to the source location than the inner one.}
 \label{fig:source-scans}
\end{figure}

Figure~\ref{fig:source-scans} shows the dependence on the source center at fixed total current, and hence fixed $b=qI/m$. This protocol does not keep the local magnetic-field strength or the magnetic dipole moment fixed. The current-center dependence is generally weaker for the inner marginal radius than for the detached outer boundary. 

The curves are therefore specific to the fixed-current protocol. Since the interior uniform-field amplitude satisfies $B_{\rm in}=2IC(r_0)$, a source-radius scan at fixed $B_{\rm in}$ and fixed $q/m$ would keep $\beta=bC(r_0)$ fixed and would require $b(r_0)\propto C(r_0)^{-1}$. At fixed source magnetic dipole moment, $b(r_0)$ would instead be inversely proportional to the dipole moment per unit current. In the distant-loop limit these prescriptions give $b\propto r_0$ and $b\propto r_0^{-2}$, respectively. Alternative normalizations would therefore change the quantitative source-radius curves; Fig.~\ref{fig:source-scans} is intended to isolate the geometric effect of moving a source whose integrated current is held fixed.

\begin{figure}[htbp]
 \centering
 \begin{minipage}{0.49\textwidth}\centering
  \includegraphics[width=\linewidth]{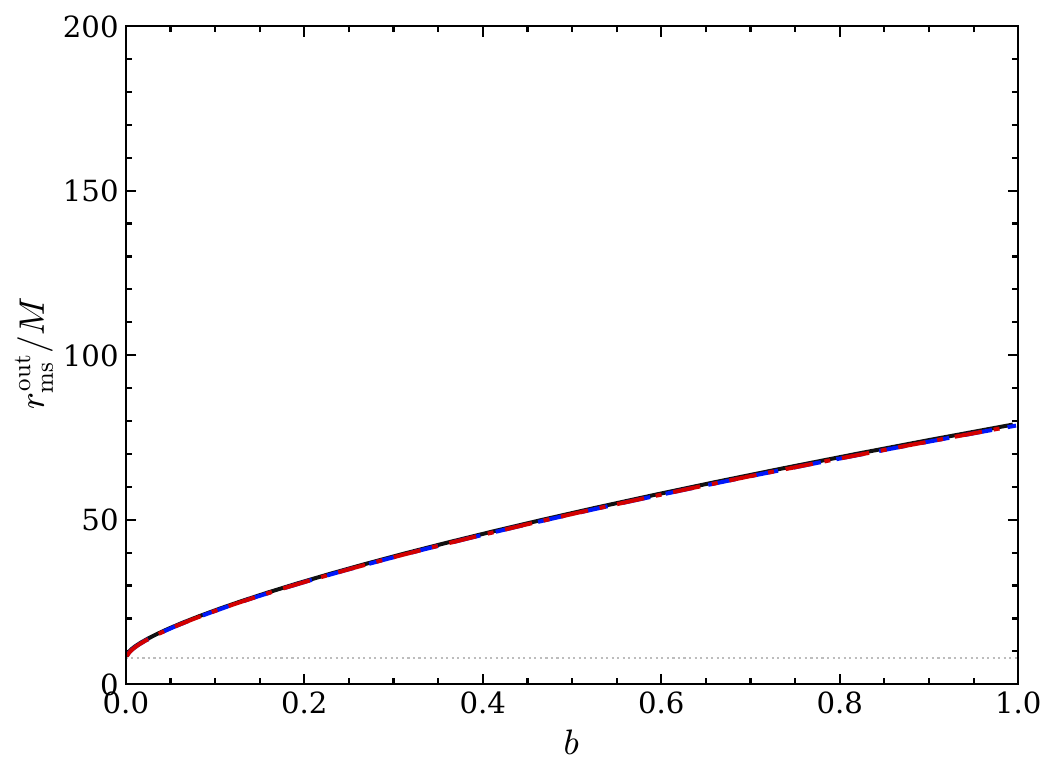}\\[-1mm](a) $r_0/M=8$
 \end{minipage}\hfill
 \begin{minipage}{0.49\textwidth}\centering
  \includegraphics[width=\linewidth]{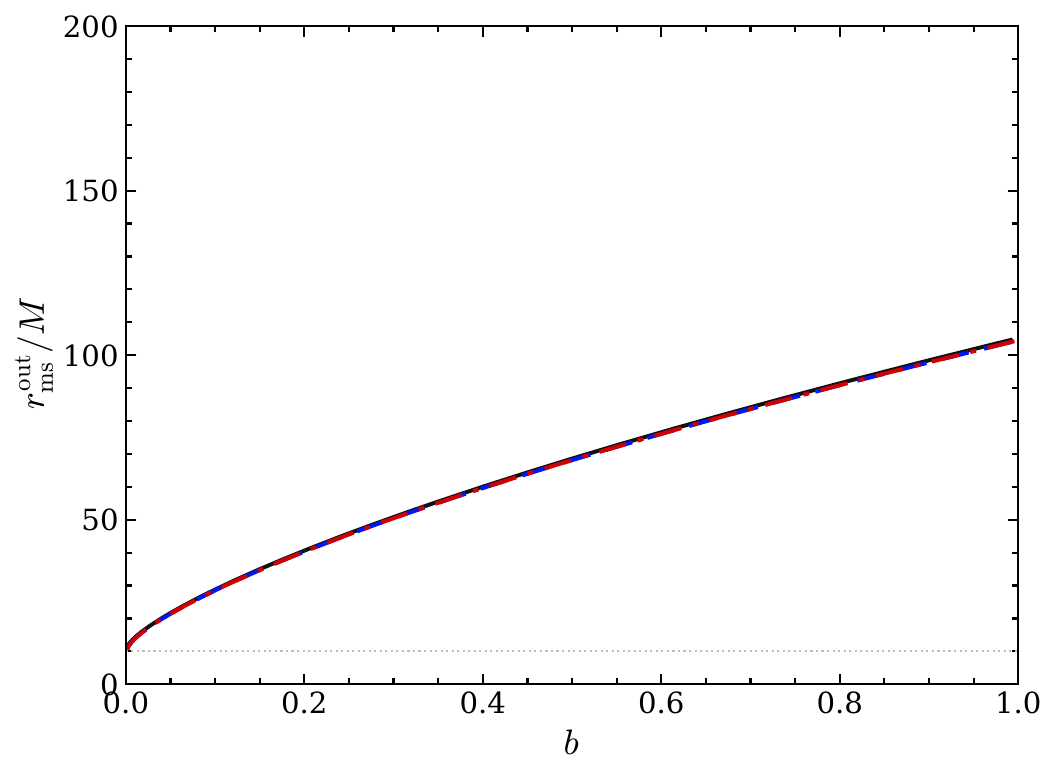}\\[-1mm](b) $r_0/M=10$
 \end{minipage}
 \vspace{2mm}
 \begin{minipage}{0.49\textwidth}\centering
  \includegraphics[width=\linewidth]{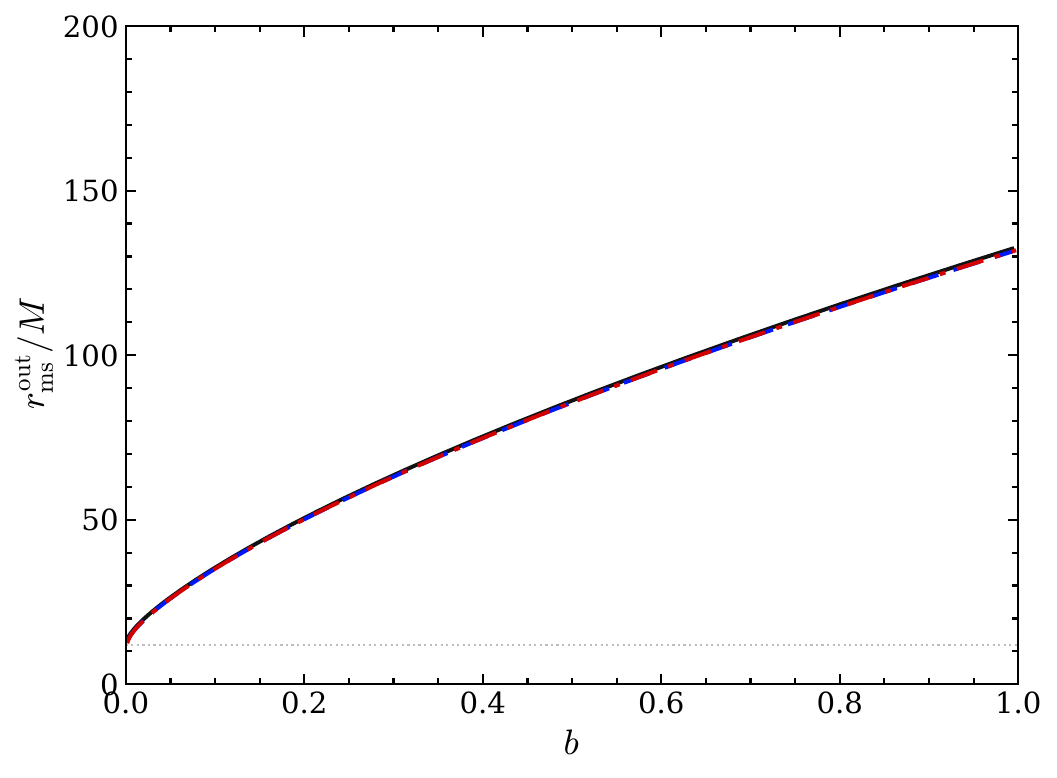}\\[-1mm](c) $r_0/M=12$
 \end{minipage}\hfill
 \begin{minipage}{0.49\textwidth}\centering
  \includegraphics[width=\linewidth]{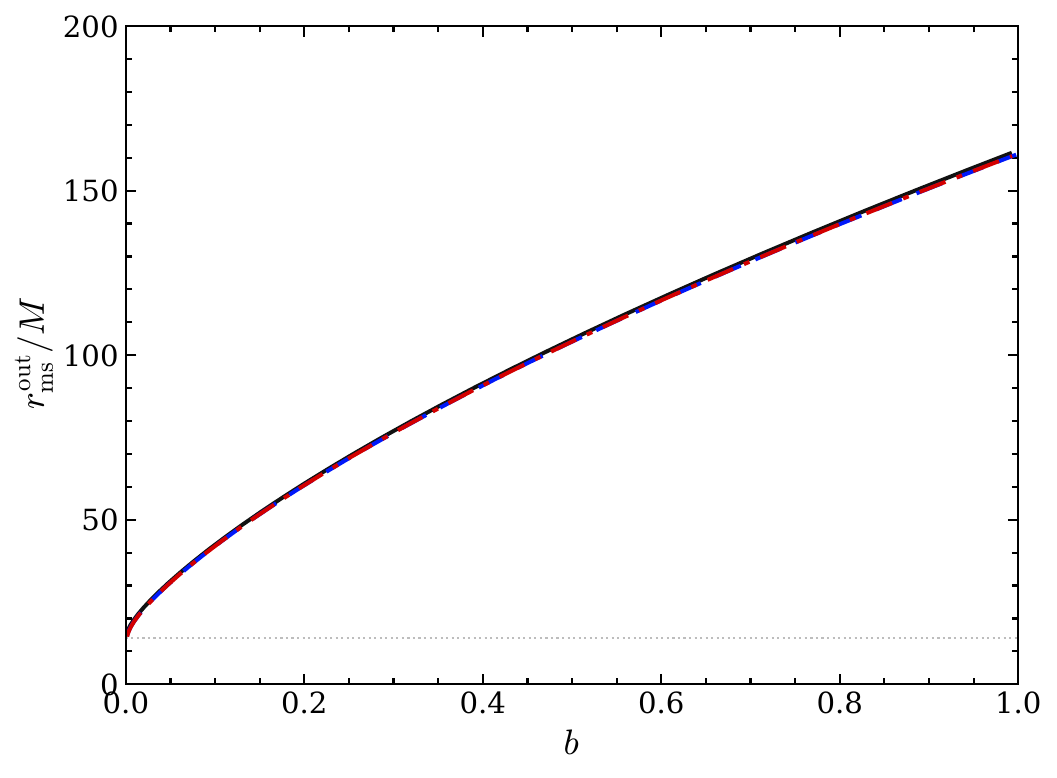}\\[-1mm](d) $r_0/M=14$
 \end{minipage}
 \caption{Detached outer radial marginal-stability radius $\msout/M$ as a function of positive coupling $b$ for four source centers. Solid black: ideal thin loop; blue dashed: Gaussian torus; red dash-dotted: compact bump torus with matched widths. Every comparison is made at the same total current; the horizontal dotted line marks $r=r_0$. The three models agree away from the source, whereas the finite-width models remain regular at the source and the ideal loop does not.}
 \label{fig:model-comparison}
\end{figure}

The thin loop, Gaussian torus, and compact bump torus agree closely away from the source when compared at the same total current. This is the natural zero-width comparison: it keeps the integrated current fixed while the source is narrowed. It is not a comparison of the local field at the conductor, where the ideal thin-loop field diverges. Figure~\ref{fig:model-comparison} shows that changing the source center has a larger effect on the detached outer boundary than changing the regularization profile. Close to the source, the finite-width models are the physically meaningful ones; the thin loop is not used there.

\section{Off-equatorial circular orbits}\label{sec:halo}

The equatorial plane is reflection invariant, but not every circular orbit must be equatorial. Such stable off-equatorial configurations are usually called halo orbits~\cite{Kovar2008}. An orbit at fixed $r$ and fixed $\theta\neq\pi/2$ satisfies
\begin{equation}\label{eq:halo-stationary}
 V_{,r}=0,\qquad V_{,\theta}=0.
\end{equation}
For a nontrivial orbit, the angular condition gives
\begin{equation}\label{eq:halo-pi}
 \Pi=-bA_{\phi,\theta}\tan\theta.
\end{equation}
The radial condition then fixes the orbital radius for a chosen $b$ and $\Lz$. Stability is tested with the Hessian
\begin{equation}\label{eq:hessian}
 H=
 \begin{pmatrix}
  V_{,rr}&V_{,r\theta}\\
  V_{,\theta r}&V_{,\theta\theta}
 \end{pmatrix}.
\end{equation}
Outside the horizon, the kinetic metric in the $(r,\theta)$ sector is positive definite, so a stable off-equatorial circular orbit requires
\begin{equation}\label{eq:halo-stability}
 V_{,rr}>0,
 \qquad \det H>0.
\end{equation}

\begin{figure}[htbp]
 \centering
 \includegraphics[width=0.49\textwidth]{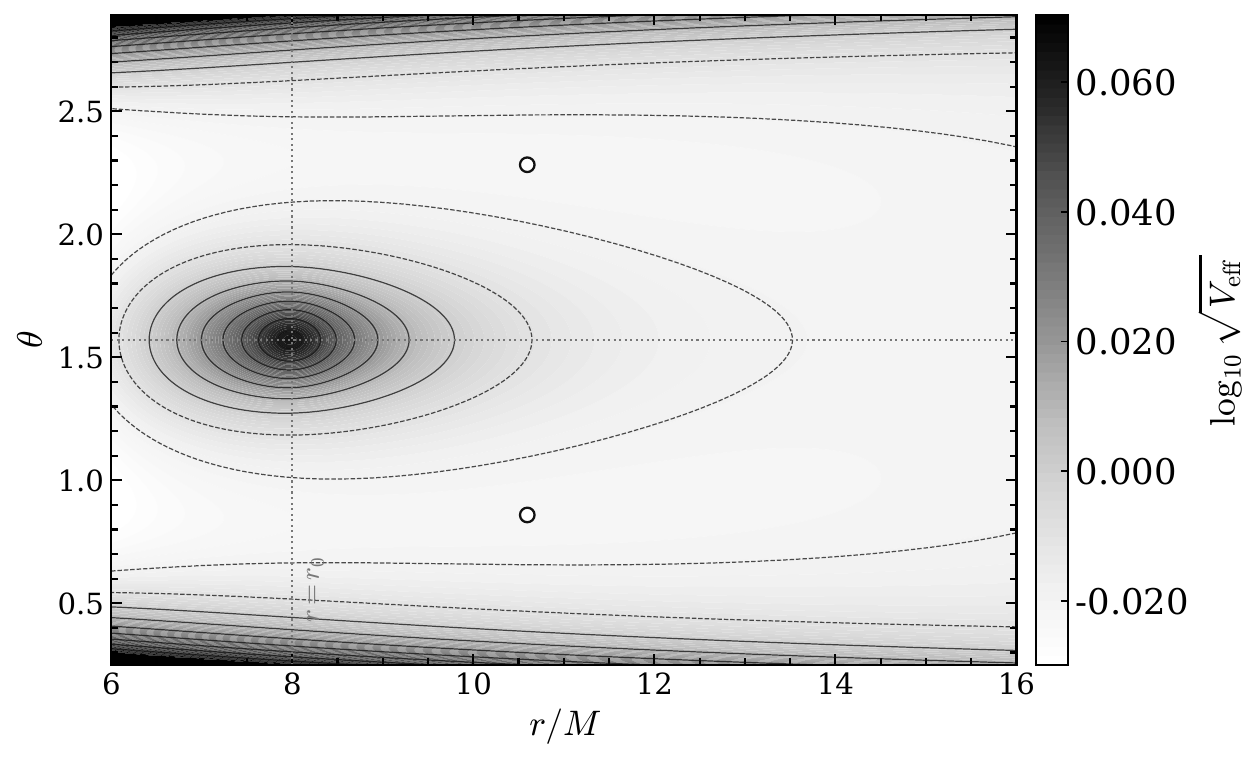}\hfill
 \includegraphics[width=0.49\textwidth]{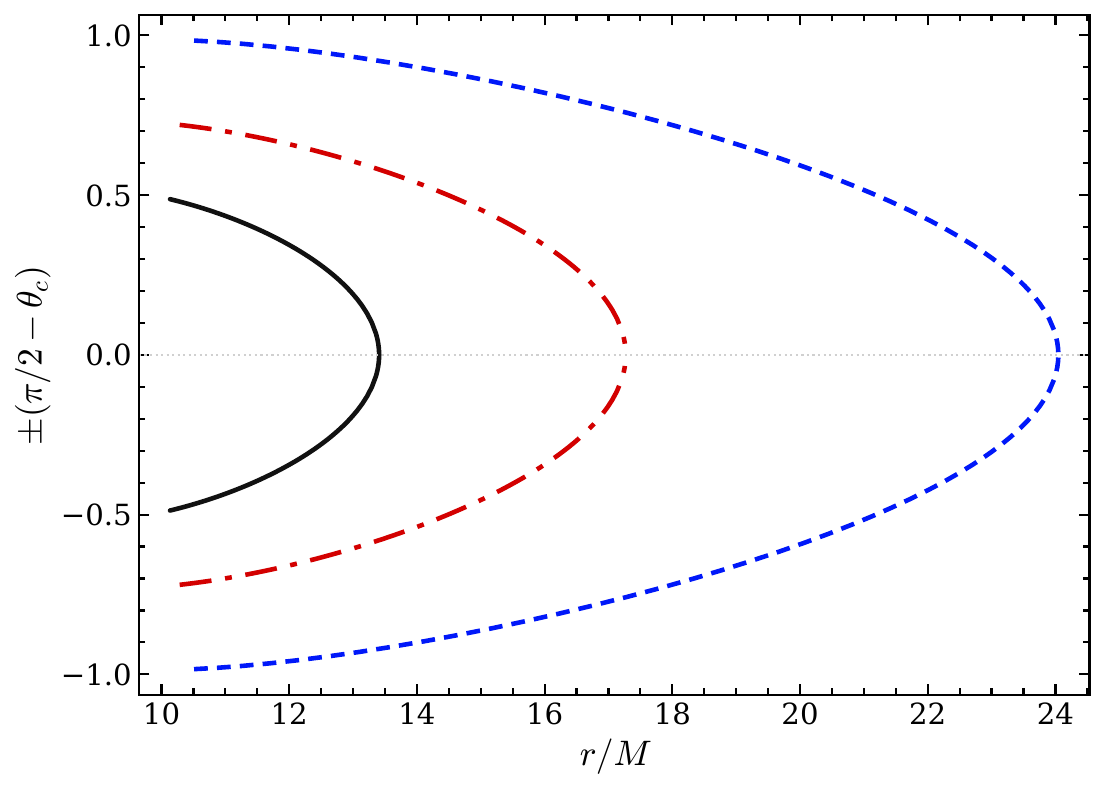}
 \caption{Representative off-equatorial circular orbits. Left: logarithm of the effective-potential energy surface for $b=-0.10$ and $\Lz=1.7402454M$; open circles mark the symmetric stable minima, the vertical dotted line marks $r=r_0$, and the horizontal dotted line is the equator. Right: stable families shown as the signed angular displacement from the equator for $b=-0.05$ (solid black), $-0.10$ (red dash-dotted), and $-0.20$ (blue short-dashed). The displayed families establish existence but are not an exhaustive map of the $(b,\Lz)$ plane.}
 \label{fig:halo}
\end{figure}

Figure~\ref{fig:halo} shows representative stable off-equatorial families. For $b=-0.10$ and $\Lz=1.7402454M$, the effective potential has a symmetric pair of minima at
\begin{align}\label{eq:halo-example}
 r_c&=10.596M,\qquad \theta_c=0.8588382,\\
 \pi-\theta_c&=2.2827545.
\end{align}
The orbit has $\E=0.9501539$, $V_{,rr}=4.65230\times10^{-4}$, and $\det H=8.38661\times10^{-5}$, and is therefore stable. Varying $\Lz$ at fixed $b$ traces the continuous symmetric families in the right panel. The branches meet the equatorial plane at a vertical-marginal endpoint. A similar connection between vertical marginality of equatorial motion and the emergence of stable off-equatorial families occurs in relativistic dipole magnetospheres generated inside compact black-hole mimickers~\cite{StuchlikVrbaTursunov2026}. All stable off-equatorial families shown in Fig.~\ref{fig:halo} satisfy $\E<1$ and are therefore bound in the conservative test-particle sense.

The calculation is intended to establish the existence and stability of these families, not to provide an exhaustive phase diagram in the $(b,\Lz)$ plane. In the chosen $\Lz>0$ sector, the representative families shown have $b<0$. The symmetry in Eq.~\eqref{eq:symmetry} maps each of them to an equivalent family with $b>0$ and $\Lz<0$. Other branches outside the displayed parameter intervals are not excluded.

These halo families are not the end states of the vertically unstable $b=+0.10$, $\Lz>0$ equatorial orbit. The parameters $b$ and $\Lz$ are conserved, while the plotted families lie in the $b<0$, $\Lz>0$ sector. Moreover, a conservative trajectory cannot settle into a potential minimum without dissipation. A numerical search at the same $b$ and $\Lz$ found no stable off-equatorial minimum.

Physically, a stable halo orbit is a local minimum of the two-dimensional conservative effective potential. A particle placed sufficiently close to such a minimum undergoes bounded radial--vertical oscillations, but a generic particle does not migrate into the minimum without a dissipative mechanism. Such configurations may therefore be relevant to charged subpopulations in a weakly collisional magnetosphere or above and below a disk if particles are injected into their local basin of stability or if weak dissipation populates it. Their quantitative location will be modified by plasma pressure, collective electromagnetic fields, radiation reaction, and time dependence. The broad-source calculation in \ref{app:convergence} nevertheless confirms that the representative stable halo family is not restricted to a very narrow current ring.

\section{Conclusion}\label{sec:conclusion}

We studied circular orbits of charged particles around a Schwarzschild black hole threaded by the magnetic field of a smooth finite-width equatorial current distribution. The field was constructed directly from Maxwell's equations and normalized by the signed total current. The finite-width source removes the singularity of an ideal current ring, while the thin loop remains a useful exterior check.

The distant-loop limit fixes the physical sign: for the chosen positive-current orientation, the inner marginally stable radius approaches the horizon at large positive coupling. For positive $b$, the inner and distant stable regions can be separated by a radially unstable interval. The orbit at $b=+0.10$ and $r=10M$ is radially stable but vertically unstable, as verified by direct integration. For negative $b$, the stable regions can instead be separated mainly by a range in which no admissible positive-angular-momentum orbit exists.

The distinction between radial stability, vertical stability, and bound-orbit status changes the physical picture. A radial band can contain vertically unstable or unbound segments, and the two roots of the circular-orbit equation can coexist with different properties. For approximately circular disk motion, local radial and vertical stability are the primary test-particle requirements. The condition $\E<1$ identifies the bound part of this set, but it is not a strict disk requirement once dissipation or collective electromagnetic confinement is present.

The same current-generated field admits stable off-equatorial circular orbits. These occur as reflection-symmetric minima of the full two-dimensional effective potential and form continuous families as the canonical angular momentum is varied. A finite-width source therefore does more than shift the Schwarzschild ISCO: it changes the topology and stability content of the circular-orbit set.

The astrophysical interpretation should remain cautious. The gaps found here are species-dependent test-particle features. The current profile is prescribed rather than obtained from a self-consistent plasma equilibrium, and the model neglects plasma pressure and collisions, charge separation, collective electromagnetic response, radiation reaction, source time dependence, and gravitational backreaction of the field and current. These effects may fill, shift, or reshape the stability and existence gaps. In a collisionless or weakly collisional region, however, the signed stability structure can provide a useful guide to where charged populations are depleted or redistributed. Determining whether these features survive in a quasi-neutral disk requires a kinetic, force-free, or magnetohydrodynamic treatment with a self-consistent current distribution.

The Schwarzschild background is a second deliberate limitation. Astrophysical black holes generally rotate, so a Kerr extension would introduce frame dragging and change the relation between canonical and mechanical angular momentum; depending on the electromagnetic configuration, additional electric-field terms may also enter. A Kerr--Newman extension would further include a net black-hole charge. It is therefore important to test whether the existence gaps, vertical-instability regions, and halo families found here persist in rotating backgrounds. Tilted or displaced current distributions provide another natural extension because breaking equatorial reflection symmetry can qualitatively modify the off-equatorial branches.

\section*{Data availability}

The numerical data and source code supporting the findings of this article are provided as supplementary data with the submission.

\appendix
\renewcommand{\thesection}{Appendix \Alph{section}}

\section{Multipole field and numerical construction}\label{app:field}

The angular basis satisfies
\begin{equation}\label{eq:orthogonality}
 \int_0^\pi\frac{\Theta_\ell(\theta)\Theta_{\ell'}(\theta)}{\sin\theta}\dd\theta
 =\frac{2\ell(\ell+1)}{2\ell+1}\delta_{\ell\ell'}.
\end{equation}

With the sign in Eq.~\eqref{eq:unit-field}, the projected source is
\begin{equation}\label{eq:source-projection}
 S_\ell(r)=-4\pi\frac{2\ell+1}{2\ell(\ell+1)}
 \int_0^\pi\rho(r,\theta)\Theta_\ell(\theta)\dd\theta.
\end{equation}

The homogeneous radial equation has one solution regular at the horizon and one decaying at infinity. With $v=2M/r$,
\begin{align}
 R_\ell^\infty&=v^\ell\,{}_2F_1(\ell,\ell+2;2\ell+2;v),\\
 R_\ell^H&=v^\ell\,{}_2F_1(\ell,\ell+2;1;1-v).
\end{align}
Their Wronskian,
\begin{equation}
 W_\ell=f\left(R_\ell^H\frac{\dd R_\ell^\infty}{\dd r}
 -R_\ell^\infty\frac{\dd R_\ell^H}{\dd r}\right),
\end{equation}
is constant. For the normalization above,
\begin{equation}\label{eq:wronskian-value}
 W_\ell^{-1}=-2M\,
 \frac{\Gamma(\ell)\Gamma(\ell+2)}{\Gamma(2\ell+2)}.
\end{equation}
The Green-function solution is
\begin{multline}\label{eq:green}
 a_\ell(r)=\frac{1}{W_\ell}\bigg[
 R_\ell^\infty(r)\int_{2M}^{r}R_\ell^H(r')S_\ell(r')\dd r'\\
 +R_\ell^H(r)\int_{r}^{\infty}R_\ell^\infty(r')S_\ell(r')\dd r'\bigg].
\end{multline}

Odd multipoles are retained through $\ell_{\max}$. The hypergeometric functions and their analytic derivative identities are evaluated in double precision. The radial grid begins at $r=2.0001M$, so the horizon endpoint is never evaluated directly. Equation~\eqref{eq:wronskian-value} and the mode equation are monitored for every retained multipole. The potential and all first and second derivatives used in the orbit tests are reconstructed from the same expansion. The maximum residual of the radial mode equation is approximately $3.0\times10^{-15}$ on the equator and $3.5\times10^{-14}$ on the two-dimensional validation grid. An independent spline-derivative check agrees at the level of $5.4\times10^{-6}$.

A dense radial grid locates each boundary bracket, which is then refined with a one-dimensional root solver. The reference root tolerance is $2\times10^{-12}M$.

For reference, the explicit radial Hessian at fixed $\Lz$ is
\begin{align}\label{eq:vrr-explicit}
 V_{0,rr}={}&f''\left(1+\frac{\Pi^2}{r^2}\right)\nonumber\\
 &+2f'\left(\frac{2\Pi\Pi'}{r^2}-\frac{2\Pi^2}{r^3}\right)\nonumber\\
 &+f\left[\frac{2(\Pi'^2+\Pi\Pi'')}{r^2}
 -\frac{8\Pi\Pi'}{r^3}+\frac{6\Pi^2}{r^4}\right],\nonumber\\
 \Pi'={}&-bA_{\phi,r},\qquad \Pi''=-bA_{\phi,rr}.
\end{align}

\section{Convergence and direct checks}\label{app:convergence}

The Schwarzschild limit gives $r_{\rm ISCO}=6M$, $\Lz=2\sqrt{3}M$, and $\E=\sqrt{8/9}$ to numerical precision.

Table~\ref{tab:convergence} summarizes the sensitivity of the three positive-coupling boundaries to the multipole truncation, angular quadrature, field grid, source quadrature, and outer radial boundary. The field calculation uses $r_{\max}=1250M$ in the reference run.

\begin{table}[htbp]
 \caption{Representative radial intervals for the default source. ``Radial'' means Eq.~\eqref{eq:radial-stable}; ``local'' means radial and vertical stability; ``bound local'' also imposes Eq.~\eqref{eq:bound}. All radii are in units of $M$.}
 \label{tab:intervals}
 \centering
 \begin{tabular}{ccl}
 \toprule
 $b$ & Class & Radial intervals \\
 \midrule
 $-0.10$ & radial & $[4.46990,7.61937]\cup[11.62136,\infty)$\\
          & local & $[4.46990,5.49118]\cup[17.27000,\infty)$\\
          & bound local & $[17.27000,\infty)$\\[1mm]
 $+0.10$ & radial & $[4.83319,11.62136]\cup[22.27805,\infty)$\\
          & local & $[4.83319,8.38195]\cup[22.27805,\infty)$\\
          & bound local & $[4.83319,8.04742]\cup[22.27805,\infty)$\\
 \bottomrule
 \end{tabular}
\end{table}

\Needspace{11\baselineskip}
For $b=+0.10$, the orbit at $r=10M$ lies in the gray region of Fig.~\ref{fig:signed-map}. Its constants and stability curvatures are
\begin{align}\label{eq:vertical-example}
 \Lz&=1.4815831M,\qquad \E=0.9059624,\\
 V_{0,rr}&=1.72940\times10^{-2},\qquad
 K_\theta=-5.80390\times10^{-1}.
\end{align}
It is radially stable but vertically unstable. For this orbit, the kinematic and magnetic contributions to Eq.~\eqref{eq:Ktheta} are $+4.15357\times10^{-2}$ and $-6.21926\times10^{-1}$, respectively. The magnetic curvature term therefore dominates and reverses the sign of $K_\theta$. For $b=-0.10$, bound and locally stable motion begins only in the outer dark-blue region at $17.27000M$.

For the reference calculation, the three $b=+0.10$ edges are $\msin/M=4.833188507$, $r_{\rm loc}^{\rm up}/M=8.381950256$, and $\msout/M=22.278052066$. Here $r_{\rm loc}^{\rm up}$ is the upper end of the inner region that is locally stable after taking the union over both circular-orbit roots. For this case it is a radial-marginality boundary of the second root, not a vertical-marginality point.

\begin{table}[htbp]
 \caption{Numerical sensitivity of the three reference boundaries. The last column is the largest absolute change among $\msin$, $r_{\rm loc}^{\rm up}$, and $\msout$, and all radius changes are in units of $M$. The reference calculation uses $\ell_{\max}=81$, $N_\theta=220$, $6998$ source-adapted field-grid points, $8001$ source-quadrature points, and $r_{\max}=1250M$.}
 \label{tab:convergence}
 \centering
 \begin{tabular}{lc}
 \toprule
 Variation & $\max|\Delta r|/M$\\
 \midrule
 $\ell_{\max}=41$ & $2.6\times10^{-6}$\\
 $N_\theta=160$ & $1.9\times10^{-13}$\\
 $3848$ field-grid points & $1.5\times10^{-9}$\\
 $4001$ source points & $3.0\times10^{-8}$\\
 $r_{\max}=180M$ & $1.7\times10^{-10}$\\
 \bottomrule
 \end{tabular}
\end{table}
Changing the scalar root tolerance from $2\times10^{-8}M$ to $2\times10^{-12}M$ changes any of these radii by less than $1.2\times10^{-7}M$. The middle edge is deliberately not described as a purely vertical boundary because the locally stable union can change from one algebraic root to the other near the source.

The narrow-source width study described below Eq.~\eqref{eq:default-source} gives an upper inner locally stable edge between $8.21M$ and $8.69M$ for $b=+0.10$, and between $5.40M$ and $5.84M$ for $b=-0.10$. The matched compact-bump values are $8.40M$ and $5.50M$, respectively. We also tested a much broader Gaussian source with $\sigma_r=1.60M$ and $\sigma_\mu=0.20$, corresponding to $\sigma_r/r_0=0.20$. Table~\ref{tab:broad-source} shows that the two separated locally stable sectors survive for both signs of $b$.

\begin{table}[htbp]
 \caption{Locally stable radial intervals for the default and broad Gaussian sources. All radii are in units of $M$. The broad case has $\sigma_r/r_0=0.20$.}
 \label{tab:broad-source}
 \centering
 \begin{tabular}{cccc}
 \toprule
 $\sigma_r/M$ & $\sigma_\mu$ & $b$ & Locally stable intervals \\
 \midrule
 $0.20$ & $0.10$ & $-0.10$ & $[4.46990,5.49118]\cup[17.27000,\infty)$ \\
 $0.20$ & $0.10$ & $+0.10$ & $[4.83319,8.38195]\cup[22.27805,\infty)$ \\
 $1.60$ & $0.20$ & $-0.10$ & $[4.76201,5.18643]\cup[17.53942,\infty)$ \\
 $1.60$ & $0.20$ & $+0.10$ & $[4.58687,10.72731]\cup[22.49135,\infty)$ \\
 \bottomrule
 \end{tabular}
\end{table}
For the same broad source, a representative stable off-equatorial orbit at $b=-0.10$ and $r=10.6M$ occurs at $\theta=0.866917$, with $\Lz=1.78131M$, $\E=0.951113$, $V_{,rr}=3.03\times10^{-4}$, and $\det H=4.36\times10^{-5}$. Thus both the separated equatorial stability structure and a stable halo family persist when the radial source width is increased to about twenty percent of the source radius. The quantitative boundaries remain source-model dependent, as expected.

For the vertical perturbation check in Eq.~\eqref{eq:vertical-example}, the initial conditions are $r(0)=10M$, $\dot r(0)=0$, and $\theta(0)=\pi/2+10^{-4}$, with $b=+0.10$ and with $\E$ and $\Lz$ fixed to the circular-orbit values. The normalization condition fixes $\dot\theta(0)$. The integration reaches $|\theta-\pi/2|=0.35$ at $\tau/M=136.363$, with a maximum normalization drift of $2.3\times10^{-14}$. Continuing the same trajectory to a horizon event at $r=2.001M$ gives $\tau/M=164.642$. Thus this particular perturbation is captured by the black hole rather than settling into a halo orbit. This is one trajectory; local vertical instability alone does not determine the fate of every nearby initial condition.

\section{Distant-loop sign check}\label{app:large-loop}

\begin{figure}[htbp]
 \includegraphics[width=\columnwidth]{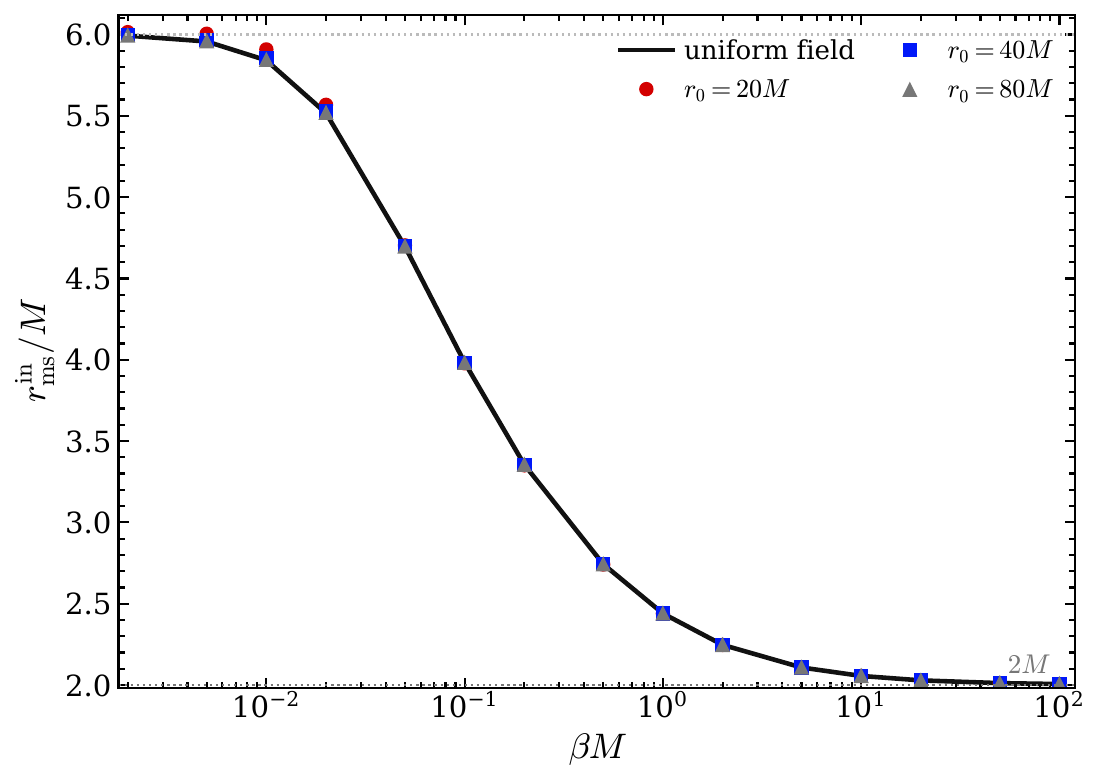}
 \caption{Distant-loop sign and normalization check. The solid curve is the exact uniform-field calculation; symbols are finite-width Gaussian sources after rescaling to $\beta=bC(r_0)$, with $C(r_0)$ extracted from the isolated $\ell=1$ interior mode using Eq.~\eqref{eq:C-extraction}. The collapse of the finite-source results and the approach to $2M$ at large positive $\beta M$ fix the sign used throughout the paper.}
 \label{fig:large-loop}
\end{figure}

When $r_0\gg M$, the black-hole neighborhood lies deep inside the current distribution and Eq.~\eqref{eq:distant-loop} applies. The effective uniform-field parameter is $\beta=bC(r_0)$. The exact leading field $A_\phi=r^2\sin^2\theta$ gives, at large positive coupling, the following solution of the circular and marginal-stability equations:
\begin{equation}\label{eq:large-beta-asymptotic}
 \frac{\msin}{M}=2+\frac{1}{\sqrt{3}\,\beta M}
 +O\!\left((\beta M)^{-2}\right).
\end{equation}
Thus $\msin\rightarrow2M$ when $\beta M\rightarrow+\infty$. For each finite-width source, $C(r_0)$ is extracted directly from the isolated $\ell=1$ multipole rather than from the full field at a single point. Since $\Theta_1=-\sin^2\theta$ and the horizon-regular $\ell=1$ solution in the source-free interior is proportional to $r^2$, the corresponding radial coefficient has the form $a_1(r)=-C(r_0)r^2$. We therefore evaluate
\begin{equation}\label{eq:C-extraction}
 C(r_0)=-\frac{a_1(r_*)}{r_*^2},\qquad r_*=4M,
\end{equation}
and verified that the ratio is independent of the chosen source-free interior radius to numerical precision. This extraction removes the higher-multipole contamination that would be present in a one-point estimate from the full equatorial field. Figure~\ref{fig:large-loop} compares the uniform-field result with finite-width sources at $r_0/M=20$, $40$, and $80$ after rescaling by this coefficient. For these three sources, $C(r_0)r_0/\pi=1.07086$, $1.02870$, and $1.00895$, respectively, showing the approach to the $C\simeq\pi/r_0$ scaling of Eq.~\eqref{eq:C-scaling}. The curves collapse onto the uniform-field branch and approach the horizon from above. Since $C(r_0)>0$ by the fixed current orientation, the branch corresponds to large positive $b$.

\end{document}